\documentclass[11pt,letterpaper]{article}
\usepackage[T1]{fontenc}
\usepackage{lmodern}
\usepackage[margin=1in]{geometry}
\usepackage{amsmath,amsthm,mathtools}
\usepackage{newtxtext,newtxmath}
\usepackage{microtype,enumitem}
\usepackage{booktabs}
\usepackage{tikz}
\usetikzlibrary{arrows.meta}
\usepackage[font=small,labelfont=bf]{caption}
\usepackage{xurl}
\definecolor{ink}{HTML}{163B5D}
\definecolor{accent}{HTML}{006A64}
\usepackage[colorlinks,linkcolor=ink,citecolor=accent,urlcolor=accent,
  pdftitle={A Four-Thirds Upper Bound for Pancake Sorting},
pdfauthor={Chaoyang Qin and Xiaoming Sun and Chengu Wang}]{hyperref}
\usepackage[capitalize,noabbrev]{cleveref}
\crefname{claim}{Claim}{Claims}
\crefname{remark}{Remark}{Remarks}
\newtheorem{theorem}{Theorem}
\newtheorem{lemma}[theorem]{Lemma}
\newtheorem{proposition}[theorem]{Proposition}
\newtheorem{claim}[theorem]{Claim}
\theoremstyle{remark}
\newtheorem{remark}[theorem]{Remark}
\newcommand{\eps}{\varepsilon}
\newcommand{\ord}{\mathcal N}
\newcommand{\word}[1]{\texttt{#1}}

\title{A Four-Thirds Upper Bound for Pancake Sorting}

\author{
  Chaoyang Qin\thanks{State Key Lab of Processors, Institute of Computing
    Technology, Chinese Academy of Sciences, Beijing, China; University of
    Chinese Academy of Sciences, Beijing, China.
  \texttt{qinchaoyang25s@ict.ac.cn}.}
  \and
  Xiaoming Sun\thanks{State Key Lab of Processors, Institute of Computing
    Technology, Chinese Academy of Sciences, Beijing, China; University of
    Chinese Academy of Sciences, Beijing, China.
  \texttt{sunxiaoming@ict.ac.cn}.}
  \and
  Chengu Wang\thanks{\texttt{wangchengu@gmail.com}.}
}

\date{}

\begin{document}
\maketitle
\begin{abstract}
  Pancake sorting seeks to arrange a stack of $n$ pancakes of distinct sizes in increasing order,
  where a flip reverses the top $k$ pancakes for some chosen $k$. We prove that $(4/3+o(1))n$ flips suffice
  for every stack.
  This improves on the leading coefficients of $18/11$ in the
  published bound of Chitturi et al.\ and $8/5$ in Amano's
  recent preprint.

  Our proof employs a meet-in-the-middle strategy:
  we construct an intermediate stack that can be reached cheaply
  from both the initial stack and the sorted target.
  The construction preserves one adjacent pair out of every three pancakes from each side,
  leaving approximately $4n/3$ pairs to be resolved.
  We precompute how to assemble the resulting segments and execute flips in repeated batches,
  so that the overhead contributes only $o(n)$ flips.

\end{abstract}

\section{Introduction}

How many flips suffice to sort a stack of $n$ pancakes of distinct
sizes? Jacob E. Goodman posed this question in 1975 as Problem~E2569
in \emph{The American Mathematical Monthly}, writing under the
pseudonym Harry Dweighter~\cite{Dweighter1975}. Label the pancakes $1,\dots,n$ by size.
Since the two sides of each pancake are indistinguishable,
an \emph{unsigned} permutation encodes only the ordering of these labels.
Stacks are written left to right, with the top pancake appearing first.

A \emph{flip} reverses the first $k$ entries for some integer $2\le k\le n$.
The \emph{pancake graph} has these permutations as its vertices,
with an edge connecting two permutations if one may be obtained
from the other by a single flip. Write $d(P,Q)$ for the distance between
two permutations, and let \(f(n)\) denote the diameter of the pancake graph.
Relabeling commutes with flips and can map any target permutation $Q$
to the identity; consequently, \(f(n)\) equals the worst-case number
of flips required to sort a stack of $n$ pancakes.

A simple greedy strategy, which repeatedly brings the largest unsorted pancake
to the top and flips it into its final position, uses at most $2n$ flips.
To identify potential improvements, observe that a flip of
the prefix $a_1\cdots a_k$ with $k<n$ alters exactly one adjacent pair:
\[
  \{a_k,a_{k+1}\}\quad\longrightarrow\quad\{a_1,a_{k+1}\}.
\]
So a flip makes at most one wanted pair, and the pancake $a_k$
that it frees is on top for the next flip. Any pair made by the
next flip contains $a_k$, so wanted pairs must be made in chains.
Planning such chains in advance is the core of our proof.

\subsection{Previous bounds}
Gates and Papadimitriou~\cite{GatesPapadimitriou} and independently
Gy\H{o}ri and Tur\'an~\cite{GyoriTuran}
established the upper bound $f(n)\le 5(n+1)/3$. The latter argument
employs suffix reversals, which correspond to prefix reversals upon
reversing the entire stack ordering. Both proofs partition the permutation
into maximal runs of consecutively valued labels, ordered in either direction
and permitting $1$ and $n$ to lie within the same run.
Once the permutation reduces to a single such run,
at most four additional flips complete the sorting procedure.

Chitturi et al.~\cite{Chitturi} improved the upper bound to
$(18/11)n+O(1)$. With $s$ singleton runs and $b$ longer runs,
they seek a sequence of flips whose length is at most the decrease
in $(18s+24b)/11$. The difficulty is already visible when the top
pancake is a singleton and its two neighbors in value are at the
bottom ends of different nonsingleton runs. The earlier four-flip
sequence can eliminate just one singleton and one longer run,
decreasing the potential by only $42/11$~\cite[Table~1, case~(3)]{Chitturi}.
Chitturi et al.\ overcome such deficits by combining successive
cases and subdividing the difficult ones.

While this manuscript was in preparation,
Amano~\cite [Theorem 1]{AmanoUpper} posted a preprint establishing
$f(n)\le\lfloor 8n/5\rfloor$ for all $n$. He assigns weights $16/10$
to singletons and $21/10$ to longer runs, with an additional $1/10$
correction applied in three problematic cases. His computer-assisted proof
provides explicit flip sequences for $390{,}006$ subcases~\cite[Table 4]{AmanoUpper}.

Some stacks force many flips that gain no correct adjacency.
Gates and Papadimitriou~\cite{GatesPapadimitriou} obtained a lower bound of
$17n/16$ for multiples of $16$. Heydari and
Sudborough~\cite[Theorem~2]{HeydariSudborough} repeated the pattern
$(1,7,5,3,6,4,2)$ on successive intervals of values and proved
that these stacks require at least $15n/14$ flips for $14\mid n$.
In earlier work, Amano~\cite[Theorem~1]{Amano} showed that these
stacks can be sorted in at most $15n/14+2$ flips when $14\mid n$
and $n\ge28$.
Thus the coefficient $15/14$ is sharp for this family.

Peczarski~\cite{Peczarski} used guarded blocks to obtain
$f(n)\ge\lfloor(15n+9)/14\rfloor$ for every $n\ge6$. In a recent
preprint, Shapko~\cite[Theorems~1 and~2]{Shapko} proved that
$q$ copies of a particular twelve-letter pattern on successive
value intervals require exactly $13q$ flips and obtained
$\liminf_{n\to\infty} f(n)/n\ge13/12$. For comparison, exact
computations give $f(18)=20$ and $f(19)=22$~\cite{Cibulka}.

\subsection{Our result}
We give a self-contained proof of the following upper bound.

\begin{theorem}\label{thm:main}
  For the unsigned pancake graph,
  \[
    \limsup_{n\to\infty} f(n)/n\le 4/3 .
  \]
\end{theorem}

Equivalently, for every $\eps>0$ there is a constant $C_\eps$ such
that every permutation of length $n$ can be sorted in at most
$(4/3+\eps)n+C_\eps$ flips. This lowers the leading coefficient
to $4/3$, compared with $18/11$ in the published bound of
Chitturi et al.~\cite{Chitturi} and $8/5$ in Amano's
preprint~\cite{AmanoUpper}.
Our argument leaves open whether $f(n)/n$ converges.

\Cref{tab:diameter-bounds} traces the leading coefficients in
the lower and upper bounds.

\begin{table}[htbp]
  \centering
  \caption{Leading coefficients in bounds on the unsigned pancake diameter.}
  \label{tab:diameter-bounds}
  \begin{tabular}{@{}llr@{}}
    \toprule
    Bound & Source & Coefficient \\
    \midrule
    Lower & Gates and Papadimitriou~\cite{GatesPapadimitriou} & $17/16 = 1.06\dots$ \\
    & Heydari and Sudborough~\cite{HeydariSudborough}  & $15/14 = 1.07\dots$ \\
    & Peczarski~\cite{Peczarski}                      & $15/14 = 1.07\dots$ \\
    & Shapko~\cite{Shapko}                            & $13/12 = 1.08\dots$ \\
    \midrule
    Upper & \textbf{\cref{thm:main}}                 & {\boldmath$4/3 = 1.33\dots$} \\
    & Amano~\cite{AmanoUpper}                         & $8/5 = 1.60\phantom{\,\ldots\,}$ \\
    & Chitturi et al.~\cite{Chitturi}                 & $18/11 = 1.63\dots$ \\
    & Gates and Papadimitriou~\cite{GatesPapadimitriou} & $5/3 = 1.66\dots$ \\
    & Gy\H{o}ri and Tur\'an~\cite{GyoriTuran}         & $5/3 = 1.66\dots$ \\
    \bottomrule
  \end{tabular}
\end{table}

\subsection{Proof overview}
We choose an intermediate order by specifying some pairs it
should share with the input $P$ and others it should share
with the target $Q$. Suppose we keep a set $F$ of neighboring
pairs from $P$ and a disjoint set $E$ from $Q$, and their union
consists of $h$ paths, counting isolated letters. From $P$ we
keep $F$ intact and make the pairs in $E$ as we cut the remaining
adjacencies. From $Q$ we interchange the roles of $E$ and $F$.
One flip per cut would give a total cost of at most
\[
  (n-|F|)+(n-|E|)=n+h,
  \qquad h=n-|F|-|E|.
\]
Keeping two pairs per three letters gives $h=n/3$ and hence
the desired coefficient, provided the extra cost is sublinear.

Choosing pairs in advance also appears in Hunter's algorithm for
sorting with both prefix and suffix reversals. Hunter pairs
consecutive values and preserves each pair once it is
joined~\cite[Section~3]{Hunter}.

Write $Q$ in triples $xyz$. Our basic rule keeps $yz$ in $Q$
and pairs $x$ with its successor in $P$ whenever it has one.
For example, take $P=153426$ and $Q=123456$. We keep $15$ and
$42$ from $P$ and $23$ and $56$ from $Q$. The common paths are
$156$ and $423$. Starting from $Q$, we can make $15$ at once
by flipping the first four letters, obtaining $432156$. But
now the only flip that makes $42$ breaks $23$. Flipping the
first three letters before making $42$ avoids this problem.
In fact, writing the flip lengths over the arrows, we can meet at
\[
  153426 \xrightarrow{2,5,2,3} 324156
  \xleftarrow{4,3,2} 123456 .
\]

To plan several flips together, we use the freedom to choose
which end of $x$ to join to its successor. Whenever both cuts
beside $x$ are available, this choice lets us extend a sequence
of cuts without increasing the number of connections between
them along the current pieces. A four-letter exchange handles
two adjacent triples that obstruct each other.

Even if both plans succeed, putting the resulting $h$ paths
in the same order could cost a linear number of flips.
We therefore pair their free ends in advance,
choosing joins that both plans can make in the course of their
flips. This leaves only $o(n)$ adjacencies on which the plans disagree.
We can reorder the remaining pieces and undo the target plan
to reach $Q$.

The extra three-letter flip in the example illustrates the other
cost. Preparing the pieces separately for every local sequence
could again take linearly many flips. We show that arbitrarily
many copies of a fixed sequence can share a bounded number of
preparatory flips when the copies are suitably chosen.

\Cref{sec:plans} states \cref{lem:two}, which gives these
two savings. \Cref{sec:quartet,sec:target} construct the plans
and deduce the theorem. \Cref{sec:glue} chooses the common joins,
and \cref{sec:count} proves the counting result that allows the
local sequences to be executed in batches.

\section{Plans for two orders}\label{sec:plans}

Give each letter two distinguishable ends. A signed flip reverses a
prefix and turns over its letters, as in the burnt pancake problem
introduced by Gates and Papadimitriou~\cite[Section~4]{GatesPapadimitriou}.
Forgetting ends converts it to an unsigned flip, possibly the identity.
A signed item can itself be a path of letters. Cibulka likewise
contracts adjacent pancakes into signed items in his average-case
algorithm for unsigned stacks~\cite[arXiv v2, proof of Theorem~8]{Cibulka}.
Any order and orientations of $j$ items can be
changed to any others with at most $3j$ flips. Work from the bottom,
bringing the desired item to the top, orienting it and sending it
to its place.

At a given stage we specify some links between ends of different
items. They form paths called \emph{pieces}. The stack is a signed
order of the pieces. Other adjacencies can be ignored. A \emph{cut}
is a specified link to be removed, and its two ends are its
\emph{slots}. We name one slot the input and the other the output.

\paragraph{Rows.}
A row visits distinct cuts $1,\ldots,k$ in order. A visit requires
the output to be on the left of the cut. Flip the prefix ending at
that output. It becomes the new top. Each visit after the first
thus makes the contact from the previous output to the current
input. Keep these $k-1$ contacts and remove the $k$ cuts from the
specified links. The first input and last output are the two
free ends of the row. The first visit can make an extra join
which we need not specify. Reversing the order of visits while
exchanging inputs and outputs prescribes the same contacts.

The cuts and contacts give two matchings on the slots. This is a
partial version of the two adjacency matchings in the signed
breakpoint graph of Bafna and Pevzner~\cite[FOCS version, Section~5.1]{BafnaPevzner},
used for signed prefix reversals by Labarre and
Cibulka~\cite[Definition~8]{LabarreCibulka}.

A row \emph{works} in a direction if some signed order of the current
pieces permits these visits in that direction. Either direction
suffices, and sometimes only one works. One successful
execution proves that the prescribed update leaves paths, since
all retained links and prescribed contacts occur in the resulting
linear stack. It adds one piece, independently of the order of
the pieces used in the test.

For example, if the cuts are on different pieces, place
them in visit order with all outputs on the left. Each
visit then leaves all later cuts untouched. The difficulty
begins when cuts share a piece.

\paragraph{Projection.}
Given a list of cuts, trace away from each slot until reaching
another listed cut or a free end. The resulting matching of
slots is the \emph{projection}. A slot is \emph{unmatched}
when its trace reaches a free end. We call the matched pairs
links of the projection. Together with the listed cuts they form paths. They
give the signed lists of cuts along the pieces, called \emph{bands},
up to order and reversal. On such a list a visit deletes
its cut and turns over the preceding list.

\begin{remark}[Monotonicity of projections]\label[remark]{rem:mono}
  If a row works in a given direction, it still works in that
  direction after any subset of its projected links is removed.
  Indeed, removing links splits bands into shorter bands. Place
  the shorter bands consecutively in the old order and orientations.
  This restores the same signed list of cuts, so each visit acts
  on the list exactly as before. Pieces with no listed cuts may
  be placed at the bottom.
\end{remark}

\paragraph{Operations.}
A plan partitions the cuts into \emph{operations}. An operation
is a fixed sequence of nonempty rows, with a direction specified
for each row. Its size is the total number of cuts in its rows.
The state after a row consists of the specified links obtained
by removing its cuts and adding its contacts. A row \emph{uses}
a piece if the piece contains one of its cuts. A pending operation
uses a piece if that piece contains a cut of any of its rows.

A \emph{boundary between operations} is the state after any
sequence of whole, distinct operations, including the empty
sequence. At a boundary no operation is partially executed.
The following lemma is proved in \cref{sec:glue,sec:count}.

\begin{lemma}[Joining two plans]\label[lemma]{lem:two}
  Fix positive integers $B,D_0$. Let $P,Q$ be two orders of the same
  $n$ letters, each divided into $\lambda$ intervals. Let $F,E$ be
  disjoint sets of adjacencies internal to the intervals of $P,Q$,
  respectively. Suppose $E\cup F$ consists of $h$ paths, counting
  isolated letters. Assume the following conditions.
  \begin{enumerate}[label=(\roman*),leftmargin=*]
    \item In $P$, the plan contracts $F$ and takes all remaining
      internal adjacencies as cuts. It visits each cut once and makes
      exactly $E$ as contacts. In $Q$ the same holds with $E,F$
      interchanged. Signs can be chosen for the letters so that
      both plans realize the same signed paths up to reversal.
    \item On each side the operations have size at most $B$ and
      \emph{work in any order}. For every permutation of the
      operations, each row works in its prescribed direction in
      the state reached just before it. The witnessing signed order
      of the pieces may depend on that state and on the row.
    \item On each side there is a fixed \emph{conflict graph} of
      maximum degree at most $D_0$ on the operations. At every
      boundary between operations, any two pending operations
      using a common piece are adjacent in this graph.
  \end{enumerate}
  Then
  \[
    d(P,Q)\le n+h+O(\lambda)+o(n).
  \]
  The constant in $O(\lambda)$ is absolute. For every $\eps>0$
  the last term is at most $\eps n$ for all $n\ge n_0(B,D_0,\eps)$,
  uniformly over the orders, partitions and plans.
\end{lemma}

When comparing the two plans, we identify the ends of each
nonsingleton path by its terminal letters. For each singleton
we fix a correspondence between its two ends in the two plans.

\section{The paths and the input plan}\label{sec:quartet}

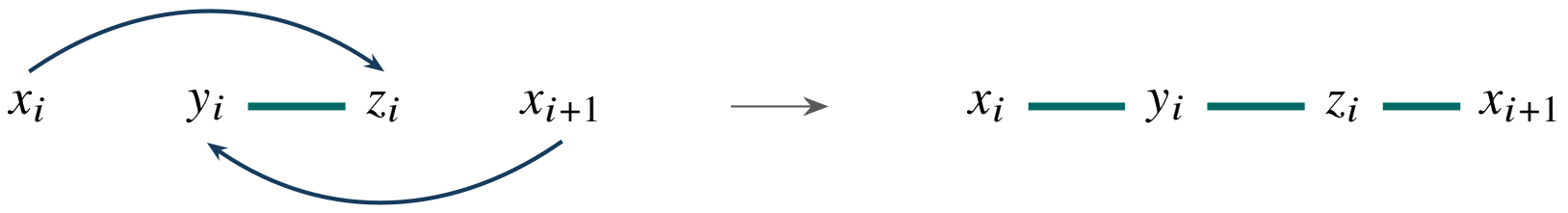
\begin{figure}[ht]
  \centering
  \begin{tikzpicture}[x=1.22cm,y=1cm,every node/.style={font=\small},
    old/.style={color=ink,thick,-{Stealth[length=4pt]}},new/.style={accent,line width=1.5pt}]
    \foreach \dx/\prefix in {0/a,5.4/b}{
      \foreach \j/\lab in {0/x_i,1/y_i,2/z_i,3/x_{i+1}}
      \node (\prefix\j) at (\j+\dx,0) {$\lab$};
      \draw[new] (\prefix1)--(\prefix2);
    }
    \draw[old] (a0.north) to[out=35,in=145] (a2.north);
    \draw[old] (a3.south) to[out=-145,in=-35] (a1.south);
    \draw[-{Stealth[length=5pt]},color=black!65] (3.95,0)--(4.5,0);
    \draw[new] (b0)--(b1) (b2)--(b3);
  \end{tikzpicture}
  \caption{The change in \eqref{eq:switch}. Arrows are successor edges
    of $P$. The horizontal edges belong to $E$. Both choices keep three
  edges on these four letters.}\label{fig:exchange}
\end{figure}

We can assume $n=3t$ by appending at most two letters to both
orders. Deleting them projects a prefix reversal to a prefix
reversal, possibly trivial, by the same deletion argument as in
Hunter~\cite[proof of Lemma~2.1]{Hunter}. Write $Q=x_1y_1z_1\cdots x_ty_tz_t$,
and write $s$ for successor in $P$. Initially take
\[
  E=\{y_i z_i:1\le i\le t\},\qquad
  F=\{x_i s(x_i):s(x_i)\text{ exists}\}.
\]
Make one change whenever
\begin{equation}\label{eq:switch}
  s(x_i)=z_i,\qquad s(x_{i+1})=y_i .
\end{equation}
Replace these two edges of $F$ by $x_i y_i,z_i x_{i+1}$ in $E$.
The exchange is shown in \cref{fig:exchange}.
Two occurrences cannot overlap since they would prescribe
different successors of a shared $x$.

The nonsingleton components of $E$ are pairs and quartets.
Only $x$'s isolated in $E$ send edges of $F$. These edges form
directed paths in $P$, each ending at a letter with no outgoing edge.
At most one such path enters each such letter. The two interior
letters of a quartet cannot receive an $F$ edge by \eqref{eq:switch}.
Thus $E\cup F$ consists of paths and
\[
  t\le h=n-|E|-|F|\le t+1 .
\]
Fix $K\ge2$. Split each order into $\lambda=\lceil n/K\rceil$
intervals of length at most $K$. For each first or last letter
of an interval delete the edges in its $E$ component and all
$F$ edges incident with that component. This costs $O(\lambda)$ edges,
since each component of $E$ has at most four letters.
All surviving edges now have both endpoints strictly inside
intervals in both orders. We allow further deletions from
$F$ in \cref{sec:sizes}.

\paragraph{Starting from the input.}

Contract $F$ in $P$. Name each item by its last letter.
Each letter of a pair or quartet names a separate item.
Write $x$ also for the cut after item $x$ when it lies
inside an interval, with slots $\mathrm{L}_x,\mathrm{R}_x$ in physical order.
These subscripts name cuts. Thus $\mathrm{L}_x$ is the right end of
letter $x$, and $\mathrm{R}_x$ is the left end of the next item.
In particular $\mathrm{L}_x \mathrm{L}_y$ joins the right ends of $x$ and $y$.
A bar turns a cut or a list of cuts over.

Make each pair or quartet in one row, and visit each remaining
cut singly. Each row is one operation. Represent a pair or quartet
by two lists $X,Y$ of consecutive cuts in $P$. For a pair, call
its letters $x,y$ and take $X=x,Y=y$. For a quartet, call its
letters $x,y,z,w$ in target order and take $X=xz,Y=wy$.
By \eqref{eq:switch}, the two cuts in each list are consecutive
in $P$. Name the lists so that $X$
comes later in $P$, reading the target path from the other
end if necessary. A \emph{stretch} is a maximal run of pending
cuts consecutive in an original interval, read in its original
direction.

\begin{lemma}[Input plan]\label[lemma]{lem:input}
  The input operations admit fixed directions that work in any
  order. At every boundary, in projection onto all pending cuts,
  each nonempty band consists of one original stretch or two
  stretches joined at their right ends by a single completed pair
  or quartet. The original left end of every stretch is unmatched
  in the projection.
\end{lemma}
\begin{proof}
  Initially each interval containing cuts gives one stretch,
  with both ends unmatched.

  Assume the assertion just before an operation. A single cut
  can always be oriented as prescribed. For a pair or quartet,
  each list is intact within a stretch. If they are in different
  pieces, present them as $YX$. If they are in one stretch, they
  already occur in that order. If they lie in two joined stretches,
  present them as $X\overline Y$. These presentations describe
  the projection onto the cuts of this row alone.

  Visit the last cut of $X$ first. The lists now agree. For a
  pair this leaves $\bar y$, so the next visit makes $\mathrm{L}_x \mathrm{L}_y$.
  For a quartet the calculation is
  \[
    wyxz\ \text{ or }\ xz\bar y\bar w
    \ \xrightarrow{z}\ \bar x\bar y\bar w
    \ \xrightarrow{w}\ yx
    \ \xrightarrow{x}\ \bar y
    \ \xrightarrow{y}\ \varnothing .
  \]
  The outputs are $\mathrm{L}_z,\mathrm{R}_w,\mathrm{L}_x,\mathrm{R}_y$. The contacts are
  $\mathrm{L}_z \mathrm{L}_w,\mathrm{R}_w \mathrm{R}_x,\mathrm{L}_x \mathrm{L}_y$, as required since $\mathrm{R}_w$ is on
  $y$ and $\mathrm{R}_x$ is on $z$. Thus the direction is independent
  of the presentation.

  To check the invariant, a single visit frees both slots.
  A pair or quartet connects the left slots of the two lists
  and frees the right slot of each last cut. For the quartet
  trace from $\mathrm{L}_x$ through $\mathrm{L}_y,\mathrm{R}_w,\mathrm{R}_x,\mathrm{L}_z$ to $\mathrm{L}_w$,
  crossing $y$ and $z$ between contacts. The slots $\mathrm{R}_z,\mathrm{R}_y$
  remain free. Thus only the portions immediately preceding the
  two lists can acquire a new connection, at their right ends.
  Any portion following a list begins with an unmatched left
  slot and can retain its old right connection. If a whole
  stretch disappears, its former right partner is released.
  This proves the assertion by induction.
\end{proof}

\section{Starting from the target}\label{sec:target}

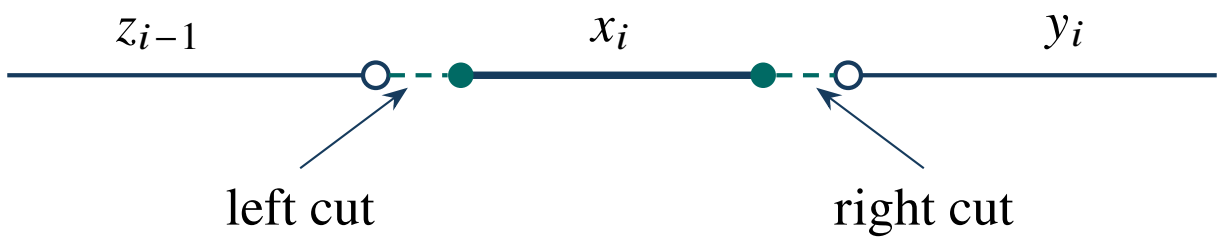
\begin{figure}[ht]
  \centering
  \begin{tikzpicture}[x=1.25cm,y=.82cm,>=Stealth,every node/.style={font=\small}]
    \draw[ink,thick] (-3.2,0)--(-1.25,0) (1.25,0)--(3.2,0);
    \draw[ink,line width=1.4pt] (-.8,0)--(.8,0);
    \node[above=1pt] at (0,0) {$x_i$};
    \node[above=1pt] at (-2.4,0) {$z_{i-1}$};
    \node[above=1pt] at (2.4,0) {$y_i$};
    \foreach \x in {-1.25,1.25} {
      \draw[draw=ink,fill=white,thick] (\x,0) circle (2.4pt);
    }
    \foreach \x in {-.8,.8} \fill[accent] (\x,0) circle (2.4pt);
    \draw[accent,densely dashed,thick] (-1.18,0)--(-.87,0) (.87,0)--(1.18,0);
    \draw[ink,->] (-1.65,-.75) -- (-1.08,-.1);
    \draw[ink,->] (1.65,-.75) -- (1.08,-.1);
    \node[below] at (-1.65,-.75) {left cut};
    \node[below] at (1.65,-.75) {right cut};
  \end{tikzpicture}
  \caption{A vertex between its cuts. Either filled slot can send
    the contact to $s(x_i)$. A request for $x_i$ uses the other filled
    slot. Requests for the neighboring letters use the indicated
  open slots.}\label{fig:vertex}
\end{figure}

Contract $E$ in $Q$. Each $x_i$ sending an edge of $F$
is a single item between two cuts. Call it a \emph{vertex}.
At its two cuts the slots on the vertex are \emph{inner} and
the other slots are \emph{outer}. See \cref{fig:vertex}.
No two vertices are adjacent.
Every cut outside these pairs of cuts is a \emph{root} with two
outer slots.

Draw one arrow from each vertex $x_i$, requesting a slot
at $s(x_i)$. If that letter is itself a vertex, request its
inner slot opposite the one it uses to send. Otherwise
request an outer slot. A letter incident with $E$ has just
one exposed end if requested, and at a singleton we can
choose either end. The arrow points to the vertex or root
owning the slot. Successors in $P$ are distinct, so no two
arrows request the same slot. An edge of $F$ already in
$Q$ gives a loop to an outer slot.

The resulting graph consists of trees directed to roots and
components with a single directed cycle. In projection onto any
whole vertices and roots, the two inner slots of each vertex
are linked across the letter. All other links join outer slots.
The following test will suffice. Call a cut
\emph{ready} when its output is on the left.

\begin{lemma}[One projected link]\label[lemma]{lem:one}
  A row with at most one link in its projection works in at least
  one direction unless the link itself is a prescribed contact.
\end{lemma}
\begin{proof}
  With no link place the cuts ready in visit order.
  In either traversal name the linked cuts $x,y$ in visit
  order and orient their piece so $x$ is ready. Just after
  visiting $x$ the linked slot of $y$
  is on the left, whichever cut came first on the piece.

  For consecutive visits choose the traversal making this
  slot an output. Reversal exchanges the roles of the cuts
  and swaps inputs with outputs, so this is possible unless
  the link is the prescribed contact, which would close a cycle.

  If visits intervene, choose the traversal making the linked
  slot of $y$ an input, if possible. Place the first intervening
  cut ready after the pair, with the other intervening cuts
  immediately before it, in reverse order and turned over.
  Its flip makes $y$ ready and puts those cuts ahead of $y$
  ready in order. If neither traversal gives an input at $y$,
  the link runs from the input of $x$ to the output of $y$.
  The piece then reads $x,y$, both ready. Put the intervening
  cuts before it, in reverse order and turned over. The flip
  at $x$ puts them ready ahead of $y$. In both constructions
  visits outside this range go ready at the two extremes
  in visit order.
\end{proof}

\subsection{Trees and a choice at every extension}\label{sec:tree}

Start with the cut at a root. Grow a row at both ends. If the
slot at an end receives an arrow from $v$, add one of the two
cuts at $v$ to the row, making the contact with its inner slot.
At the beginning of the row this slot becomes an output, and
at the end of the row it becomes an input.
Continue from the outer slot of that cut. Stop in a direction
when there is no arrow to the end in question. We call the
extensions the two \emph{arms} of the row.

At each extension the unused cut at $v$ becomes the root of a
smaller problem. It takes the arrow to its outer slot and the
arrow to the vertex itself, if present, and all their descendants.
These side problems are disjoint and exhaust the remaining cuts.
Do them first, by induction. In projecting onto any one of them
we can regard both slots of its root as outer. All other inner
links of that problem are present.

\paragraph{Effect of a side problem.}
When it is finished, each slot of its root and every removed outer
slot leads to a free end. If a slot received a contact, follow
that contact back to its sender and continue through any incoming
contact at the sender's other end. This follows predecessors
in $P$ and must terminate. Consequently the inner slots chosen
on the arms are unmatched. On the full list a completed side problem
can only delete links among surviving cuts. By the same reasoning
a completed component, including one with a cycle, can only
delete links. We will use this fact also for a further projection
onto some of the surviving cuts.

\begin{lemma}[Extending a row]\label[lemma]{lem:extend}
  Fix the current state before choosing either arm. Let a
  \emph{core} be a list of cuts with prescribed contacts between
  successive cuts. Suppose its two end slots have disjoint incoming
  trees as above. Let $m$ be the number of links in the projection
  onto the core in this state.

  One can choose the arms so that, after completing their side
  problems, the projection onto the extended row has at most $m$
  links. A link that coincides with a prescribed contact must
  already have been that same link on the core and its trace must
  have survived intact. In particular, suppose $m\le1$. Then
  the extended row works in at least one direction unless a
  core link is a prescribed contact and survives uninterrupted.
\end{lemma}
\begin{proof}
  Keep a list of the cuts chosen so far. To add $v$, trace from
  its two outer slots to the list, bypassing all other cuts.
  If both traces reach the list then, before adding $v$, their
  destinations were linked through $v$. Either choice replaces
  that link by at most one. If at most one trace reaches the list,
  take a side whose trace does not reach it.

  For this calculation sever the path at $v$, keeping only the
  chosen outer slot with an unmatched inner slot. Stop traces at the
  unused cut. This is valid because that cut will be processed
  as a side root. Its descendants can provisionally be left in
  place. Removing them in the side problem can only interrupt
  the traces. Thus we can make all choices before doing any
  side problems, and the link count never increases.

  Each added contact uses the inner slot of a chosen cut.
  Its trace crosses the vertex to the removed side root and
  ends freely. Thus no such contact is a projected link. A link
  between core slots can only survive on its original trace,
  since every change in the calculation interrupts traces or
  shortens them to a newly listed cut. This proves the assertion
  about coincidences. The final conclusion follows from
  \cref{lem:one}.
\end{proof}

For a tree the core is its root cut, so $m=0$. This completes
the induction, starting with the single cut of a childless root.
We will also use the fact that before the extended row every
vertex of its attached trees has lost at least one cut. On an
arm the unused cut has been processed as a side root, and off
the arms both cuts have been processed.

\subsection{Opening cycles}\label{sec:opening}

Give the incoming and outgoing arrows at each cycle vertex
different cuts. An incoming arrow to an outer slot fixes this
choice. Call such vertices \emph{fixed} and the others
\emph{flexible}. At least one vertex is fixed, since
inner requests alone would follow successors around
a cycle in $P$. Each arrow now gives a two-cut core with trees
at its two spare slots. These problems partition the component.

\paragraph{One start suffices.}
Two cuts on paths have at most one projected link. Thus
we can start with any arrow entering a fixed vertex unless
that link is its prescribed contact. In this case we say that
the arrow is \emph{blocked}. Once we start, the next sending inner slot
is unmatched. Indeed the other inner slot at the fixed vertex
ends freely or receives a tree contact leading to a free end.
This lets us continue round the cycle. Even an arrow to an
inner slot now leads back through its sender to a free end.
Inductively the next core has at most one link, and that link
cannot be its contact because the sending slot is unmatched.

A loop always gives a start, since the link across its vertex
joins two inner slots. If some vertex is flexible, take the
last such vertex before a fixed one. Choose its sending
inner slot to look away from
the receiver, using either choice on different pieces. This
gives a start. We are left with all vertices fixed and all
arrows blocked. They lie on one piece. Give each vertex
the direction towards its incoming cut. Along a blocked
arrow the directions face each other, since the sending
inner slot looks across the sender and the receiving
outer slot looks away from the receiver. Thus the directions
alternate.

\paragraph{Combining two arrows.}
At a right-pointing $u$ with $p\to u\to q$ use its right
cut for both arrows. Its spare left cut becomes a root,
taking the trees there and at $u$ itself. Do this rooted
problem first. The combined core is
\[
  p_{\rm right},\quad u_{\rm right},\quad q_{\rm left}.
\]
It suffices to \emph{separate $u$ from $p$}. Then the three
cuts occupy at least two pieces, giving at most one link.
The first contact crosses pieces and the second uses the now
unmatched inner slot of $u$. Thus \cref{lem:one,lem:extend} apply.

\begin{figure}[ht]
  \centering
  \begin{tikzpicture}[x=2.1cm,y=.78cm,>=Stealth,every node/.style={font=\small}]
    \foreach \x/\labelname/\direction in {0/v/\rightarrow,1/u/\rightarrow,2/p/\leftarrow,3/q/\leftarrow}{
      \node (\labelname) at (\x,0) {$\labelname$};
      \node[accent] at (\x,-.38) {$\direction$};
    }
    \draw[accent,thick,->] (v.north) to[out=40,in=140] (p.north);
    \draw[ink,thick,->] (p.west) -- (u.east);
    \draw[ink,thick,->] (u.south east) to[out=-42,in=-138] (q.south west);
    \draw[ink,thick,->] (q.north) to[out=120,in=60] (v.north);
    \draw[accent,line width=1.25pt] (.82,-.21) -- (.88,.21);
  \end{tikzpicture}
  \caption{A blocked four-cycle in physical order. The arrows below the letters
    give the directions of the entering cuts. The slash marks the left
    cut at $u$. Removing it lets us start with $v\to p$. We then do $p\to u\to q$
  in one row and finish with $q\to v$.}\label{fig:long}
\end{figure}
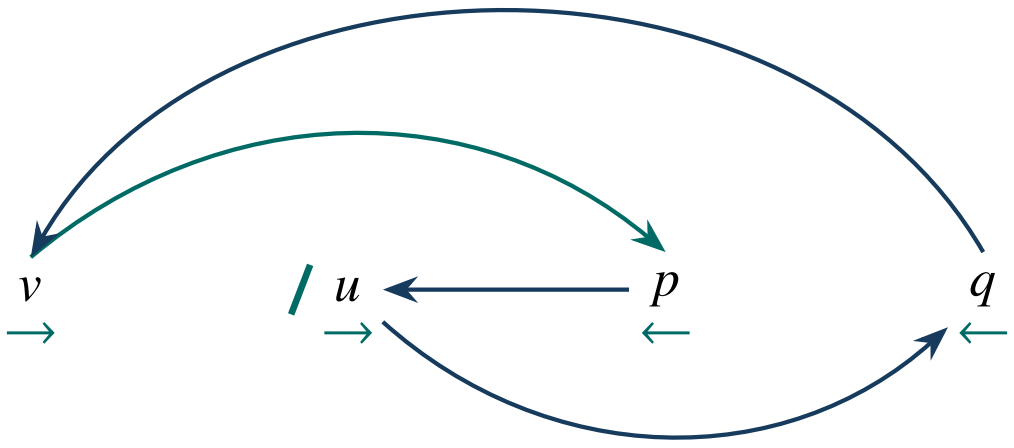

On a cycle of length at least four take the rightmost
right-pointing $u$. Write $v\to p\to u\to q$ in cycle order.
Since $v$ also points right, the physical order satisfies
$v<u<p$. Doing the left cut of $u$ unblocks $v\to p$.
Do that row. It separates $u$ from $p$, since it removes
the left cut of $p$ and its only new passage, the contact
$v\to p$, lies entirely to the left of $p$. Tree contacts
lead to free ends. Do the combined row and continue round
the cycle. \Cref{fig:long} shows the four-vertex case.

\paragraph{Two facing vertices.}\label{sec:facing}
Now $p=q$ and $u<p$. If a tree of this component has a
vertex strictly between them, start with the original
two-cut core carrying that tree. Its side problems remove
at least one cut at the intervening vertex and interrupt the
blocking link. We use this test within a collection of whole components
whose cuts form one operation. \Cref{sec:sizes} will specify
the collections.

A related interaction occurs in signed pancake sorting, where a
prefix reversal on one breakpoint cycle can orient an interleaving
cycle~\cite[proof of Lemma~4]{LabarreCibulka}. Here a cut between the facing
vertices breaks the link that blocks the row.

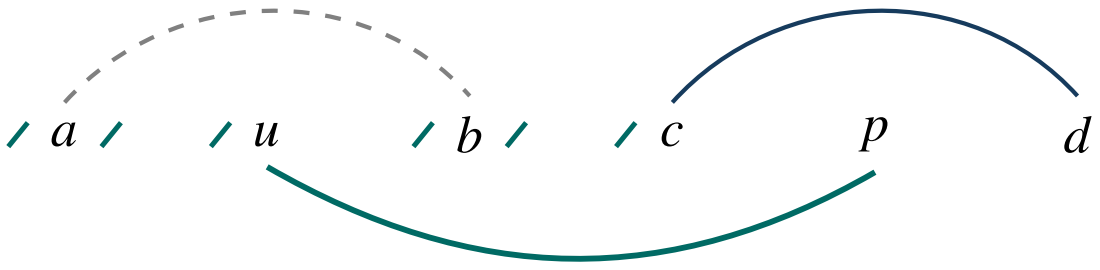
\begin{figure}[ht]
  \centering
  \begin{tikzpicture}[x=1.34cm,y=.72cm,every node/.style={font=\small}]
    \foreach \x/\v in {0/a,1/u,2/b,3/c,4/p,5/d}{
      \node (\v) at (\x,0) {$\v$};
    }
    \draw[gray,thick,dashed] (a.north) to[out=48,in=132] (b.north);
    \draw[ink,thick] (c.north) to[out=48,in=132] (d.north);
    \draw[accent,line width=1.1pt] (u.south) to[out=-30,in=-150] (p.south);
    \foreach \x in {-.23,.23,.77,1.77,2.23,2.77}
    \draw[accent,line width=.95pt] (\x-.048,-.11)--(\x+.048,.11);
  \end{tikzpicture}
  \caption{At the turn of $u,p$, the pair $a,b$ has finished
    and the left cut of $c$ is already gone. Slashes mark removed
  cuts. Either interruption suffices.}\label{fig:sweep}
\end{figure}

\begin{lemma}[Waiting pairs]\label[lemma]{lem:waiting}
  Plan one operation on the original intervals. First complete
  the rooted components and repeatedly complete any cycle component
  that can start by the preceding rules, retesting after each
  completion. Call the remaining facing pairs \emph{waiting pairs}.
  If each has a cut of this operation strictly between the right
  cut of its left vertex and the left cut of its right vertex,
  the operation can be completed.
\end{lemma}
\begin{proof}
  Write $u<p$ for the vertices of a waiting pair in physical
  order. No vertex of its own attached trees lies between them,
  since that would have allowed a start. Combine the arrows at
  each $u$. Process all spare left cuts as roots, choose the arms
  of all combined rows and finish their side problems before
  executing any combined row.

  For each core $p_{\rm right},u_{\rm right},p_{\rm left}$,
  the only possible links after processing the spare cuts are
  across $p$ and along the stretch between $u$ and $p$.
  Neither trace passes through a vertex in its own attached
  trees. Thus in \cref{lem:extend} the case of two traces
  reaching the list never occurs, since it would replace
  a link passing through such a vertex. Growing the arms adds
  no links. Other completed side problems can only remove links.

  Execute the combined rows in order of increasing $u$.
  Consider the intervening cut in the hypothesis. A root cut
  has already been removed. If the cut belongs to a tree vertex,
  at least one cut at that vertex has been removed, and both
  positions lie in the intervening stretch. For a cycle vertex
  in a completed component both cuts are gone. A waiting left
  vertex inside the stretch has lost its left cut. A waiting
  right vertex inside has its partner either inside, with the
  same interruption, or before $u$, in which case its row has
  already run. \Cref{fig:sweep} illustrates these last two cases.

  A finished pair together with its trees is a whole component
  and cannot reconnect the stretch. Hence only the link across
  $p$ can remain. Both core contacts involve $u$, so this link
  is harmless and \cref{lem:one} gives a working direction.
\end{proof}

\subsection{Bounding the operations}\label{sec:sizes}

Give each existing cut immediately beside $x_i$ index $i$.
Every other cut is an exposed $y_i z_i$ and will be treated
separately. A request for a letter
has index
\[
  \iota(x_i)=\iota(y_i)=i,\qquad \iota(z_i)=i+1 .
\]
Indeed the edge $y_i z_i$ is kept whenever either letter
is requested. If $x_i$ belongs to a quartet, its exposed
end is still at index $i$. Form a directed graph with one node
per index and an arrow $i\to\iota(s(x_i))$ for each edge of $F$.
There is at most one outgoing arrow and at most three incoming
arrows per node.

Before deleting any further arrows, consider \emph{every}
two-cycle with $i<j$, $x_i,x_j$ in one interval of $Q$, and
\[
  s(x_i)=z_{j-1},\qquad s(x_j)=y_i .
\]
These are the requests of two facing vertices whether or not
they would currently have to wait. By \eqref{eq:switch},
$j>i+1$. Identify the two nodes of each such cycle and replace
its two arrows by one to the node containing $i+1$. The pairs
are disjoint by the outdegree bound. The new outdegree is at
most one and the degree stays bounded, since each index $i+1$
is chosen at most once.

Delete $O(n/K)$ arrows to leave components of size $O(K)$.
Break the cycle, if present, in each component of size
at least $K$. Repeatedly cut off a deepest subtree of
size at least $K$ by deleting its outgoing arrow if present.
Its child subtrees each have size less than $K$, so the
part cut off has size $O(K)$ and pays for its own cut.

For a deleted original arrow drop its edge of $F$. For
a deleted replacement drop one of the corresponding two
edges, breaking the obstruction. Keep the two indices
together. A former sender now has two separate root cuts.
Any surviving request for that letter can use the cut at either
end, both of which still have the same index. All requests
therefore stay within the resulting groups of indices.

For each group with cuts, make those cuts one operation.
Visit each exposed $y_i z_i$ cut in a separate operation of
one row, since no arrow uses it.
Each operation consists of whole components. Deleting arrows
cannot create a new two-cycle, although removing a tree can
force a pair to wait. Every waiting pair $i<j$ lies in one
interval and has the two requests displayed above. Its replacement
arrow survived, since deleting it would have broken the pair.
Thus $i+1$ is in its group. The cut just before $x_{i+1}$ lies
strictly between the two vertices and is present, since the
exchange at $i$ did not occur. This verifies the hypothesis of
\cref{lem:waiting}.

\begin{lemma}[Executing the target operations in any order]\label[lemma]{lem:foreign}
  Plan each target operation separately on the original intervals,
  fixing its rows and directions. Let $U$ be one such operation.
  After any sequence of other completed operations and any prefix
  of whole rows of $U$, the projection onto the remaining cuts of
  $U$ is a submatching of the projection after that same prefix
  of $U$ alone. Consequently the fixed operations work in any order.
\end{lemma}
\begin{proof}
  Compare the two states just before the next row of $U$.
  A trace from a remaining slot of $U$ follows the same path in
  both states until it first meets a cut removed by another
  operation. In particular it may traverse contacts made by
  earlier rows of $U$, which are identical in the two states.

  At this first difference the trace reaches an outer slot of
  the removed cut. Indeed, both cuts of a vertex belong to the
  same operation, and no contact of $U$ enters a vertex of another
  operation. Thus the trace cannot first enter such a vertex from
  its inner side. If the outer slot received no contact, the
  trace stops. Otherwise follow the contact backwards to its
  sender, cross that letter and continue backwards along the
  incoming contact there, if any. Both cuts at each sender have
  been removed. Each step goes to a predecessor in $P$, so the
  trace reaches a free end without meeting a cut of $U$.

  Hence no new projected link occurs. The same comparison holds
  when tracing just to the cuts of the next row, bypassing the
  other pending cuts. By \cref{rem:mono} that row works in its
  planned direction. Induction on rows, and then on operations,
  proves the claim.
\end{proof}

\begin{proof}[Proof of \cref{thm:main} assuming \cref{lem:two}]
  Use the single-row operations of \cref{lem:input} in $P$ and
  the operations of \cref{lem:foreign} in $Q$. Their sizes are
  at most four and $O(K)$, respectively. On either side say that
  an operation meets an original interval if it has a cut there.

  In $Q$ join two operations in the conflict graph if they meet
  a common interval. After any whole operations the projection
  onto all pending cuts has only original links. Indeed, the
  first removed cut on a trace leads to a free end by the
  predecessor argument of \cref{lem:foreign}. Thus pending cuts
  on one piece come from one interval.

  In $P$ join two operations if they meet a common interval or
  if they meet intervals linked by a pair or quartet. Here two
  intervals are linked if the two lists of some pair or quartet
  lie one in each interval. By \cref{lem:input} this covers
  every shared piece at a boundary. Each interval contains at
  most $K$ cuts and is linked to at most $K$ other intervals.
  Each operation meets $O(K)$ intervals, so both conflict degrees
  are bounded in terms of $K$ alone.

  At a letter incident with both $E$ and $F$, the two edges
  use opposite ends. When only one plan assigns the ends, the
  other contracts the corresponding path and can adopt that
  assignment. Identify the two ends of each singleton arbitrarily
  in advance. Thus the signed paths agree.

  In total $h\le n/3+O(n/K+1)$. By \cref{lem:two},
  \[
    \limsup_{n\to\infty}f(n)/n\le 4/3+O(1/K) .
  \]
  Let $K$ tend to infinity.
\end{proof}

\section{Joining the plans}\label{sec:glue}

A \emph{class} is a set of rows using pairwise disjoint sets
of pieces at the start of the class. Executing one row changes
only the pieces it uses, so the rows may be taken in any order.
A \emph{schedule} partitions the rows into successive classes,
respecting the order of rows within each operation. Each row must
work in its prescribed direction at the start of its class.
We use the following proposition, proved in \cref{sec:count}.

\begin{proposition}[Batching]\label[proposition]{prop:count}
  For all positive integers $M,R$ and every $\eps>0$ there is
  an $n_0=n_0(M,R,\eps)$ with the following property. For
  $n\ge n_0$, start with pieces on $n$ letters and a plan of
  at most $M$ successive classes of rows. Assume that
  \begin{enumerate}[label=(\roman*),leftmargin=*]
    \item each row has at most $R$ cuts, and all cuts throughout
      the plan are distinct links of the initial pieces,
    \item at the start of each class the rows use pairwise
      disjoint sets of current pieces and each row works in its
      prescribed direction.
  \end{enumerate}
  From some signed order of the initial pieces one can execute
  all classes in succession, with one flip per visit and at most
  $\eps n$ additional flips in total. Each additional flip ends
  at a boundary of the current pieces, possibly at the bottom
  of the stack.
\end{proposition}

\paragraph{Proof strategy for \cref{lem:two}.}
We shall prescribe almost the same joins between common
paths in \emph{both} plans. A last output can be joined
to a first input in its class simply by concatenating
the two rows. To prescribe such a join on both sides,
we need the two ends to have opposite roles in each
plan. We also need to keep these new joins from spoiling
later rows.

For fixed operation size bound $B$ and conflict degree bound $D_0$,
we aim for an error of $O(\lambda+n/b)$ with an absolute constant.
First choose an integer $b\ge2$ bounding the number of rows per
block and set $R=bB$. Choose the discard probability $\delta$
small enough and then the path length $\ell$ large enough that
\[
  \delta+4R(1-\delta)^{\lceil\ell/R\rceil}\le 1/b .
\]
Next fix the distance threshold $g>\ell+2R$ for joins and then
the clock size $J$ in \cref{claim:balance}. Only after these
choices do we take $n$ sufficiently large.

\subsection{Balancing the ends}\label{sec:balance}

Give the last output of each row sign $+1$ and the first
input sign $-1$ in a working traversal. These signs describe
the traversal, independently of the orientations of pieces.
Except for the $2\lambda$ initial interval ends on each side,
the free ends of the common paths are exactly the signed
ends of the rows on that side.

For ends signed on both sides, form cells indexed by a class
of the $P$ plan and a class of the $Q$ plan. In each cell
sum the $P$ signs and separately the $Q$ signs. Let $\Delta$
be the sum of the absolute values of all these sums.

\begin{claim}\label[claim]{claim:balance}
  For $n$ sufficiently large in terms of $b,B,D_0$, the two
  plans admit schedules with $\Delta\le n/b+4\lambda$ and with
  the number of classes on each side bounded in terms of $b,B,D_0$
  alone.
\end{claim}
\begin{proof}
  Independently for each operation on both sides choose a
  uniform starting tick on a circular clock of $J>B$ ticks.
  Assign its rows successive ticks. Each end signed on both
  sides falls uniformly into one of the $J^2$ cells. The sum
  of the absolute cell means for either sign is at most
  $2\lambda$, since all rows balance and at most $2\lambda$
  ends have been excluded. Each cell sum has variance $O_B(n)$.
  An end's contribution is independent of all contributions
  except those sharing one of its two operations, at most $4B$
  ends. Thus $\mathbb E\Delta\le4\lambda+O_B(J^2\sqrt n)$.

  Set aside operations wrapping past tick $J$ or overlapping
  a neighbor in time. Each has probability $O(B(D_0+1)/J)$
  of this, where $D_0$ bounds the conflict degrees. Run the
  remaining ticks in order. At any time the completed operations
  can be put first, followed by the active ones, which are
  pairwise nonadjacent. Thus the active operations use disjoint
  sets of pieces and can be interleaved. More explicitly, after
  the completed operations the current state is obtained by
  running the active prefixes on those disjoint sets. Completing
  one moves it past the other prefixes without affecting them.
  Run the operations set aside last, by a proper coloring with
  $D_0+1$ colors and within colors by row index.

  Moving an end to another cell changes $\Delta$ by at most
  four. There are at most $2n$ ends, each moved only if one of
  its two operations was set aside. Thus the expected increase
  is $O(nB(D_0+1)/J)$. Choose $J$ so large that this is at
  most $n/(2b)$, then take $n$ large enough that the variance
  contribution is at most $n/(2b)$. Some choice works, with at
  most $J+B(D_0+1)$ classes per side.
\end{proof}

\subsection{Choosing the same joins on both sides}

In each cell pair ends with opposite signs in \emph{both}
coordinates. A $++$ end and a $--$ end give the same join
in the same direction. A $+-$ end and a $-+$ end give the
same join in opposite directions. Only the unordered pair
of ends matters. If the two sign sums are $S_P,S_Q$, the
differences of counts in the two pairings are $(S_P+S_Q)/2$
and $(S_P-S_Q)/2$. Thus at most $|S_P|+|S_Q|$ ends need go
unpaired in the cell.

For example, take two intervals on each side with
$P_i=a_i b_i d_i c_i$ and $Q_i=a_i\bar d_i b_i c_i$.
Keep $a_i b_i$ in $P_i$ and $b_i c_i$ in $Q_i$.
Each interval has one two-cut row making $A_i=a_i b_i c_i$.
Using the indicated prefix lengths gives
\[
  P_1P_2 \xrightarrow{2,3,6,7} \bar d_2\bar d_1 A_1 A_2 ,
  \qquad
  Q_2Q_1 \xrightarrow{1,2,5,6} d_1d_2 A_2 A_1 .
\]
The flip of length one changes a sign. Both orders now
have the same join between $d_1$ and $d_2$.

We impose one further condition. On each side form a graph
on the contracted items with all original cuts and prescribed
contacts. Keep parallel edges distinct. As we pair ends add
the corresponding \emph{join} to both graphs. Each degree
is at most four, since each slot belongs to at most one cut
and at most one contact or join.

Join two ends only if their items are at distance
greater than $g$ in both current graphs. This excludes
only boundedly many partners for each end. Match each
type greedily to its opposite until no choice remains.
Only boundedly many ends of the less frequent type are left.
Thus the set $T$ of joins satisfies
\[
  2h-2|T| \le 4\lambda+\Delta+O(1)=O(\lambda+n/b),
\]
counting the initial interval ends. On each side the graph of
all original cuts, prescribed contacts and joins in $T$ is the
\emph{full graph}. In either full graph
\emph{no cycle of length at most $g$ contains a join},
by considering its last added join.

\subsection{Concatenating rows}\label{sec:concat}

Work on either side. Both plans have $h-\lambda$ rows
since each row adds a piece. Direct the joins from last
outputs to first inputs. They string the rows into paths
and cycles within classes. There are $h-\lambda-|T|$
paths, including isolated rows.

A row of $k$ cuts traces a trail of length $2k-1$ in our
graph. From its first input cross the first cut, then the
first contact, then the second cut, and so on to its last
output. A cycle of at most $b$ rows would
therefore give a closed trail of length at most $2Bb$
containing a join. Every edge of a closed trail lies on
a cycle, so this is impossible for $g>2Bb$.

Open each cycle anywhere and split the lists into blocks
of $b$ consecutive rows and a possible shorter last block.
There are at most $n/b$ full blocks and at most one shorter
block per path or opened cycle. Since each cycle contains more
than $b$ rows, there are at most $2n/b+h-\lambda-|T|$ blocks.
Forget the joins between blocks, losing at most one join per block.
Our aim is to execute each block as a single row.
Its \emph{support} is the trail
\[
  W_1 \ \xrightarrow{\text{join}}\ W_2
  \ \xrightarrow{\text{join}}\ \cdots
  \ \xrightarrow{\text{join}}\ W_m
  \qquad (1\le m\le b)
\]
formed by the constituent row trails $W_i$ and the
intervening joins. It uses at most $R=bB$ cuts and
has length less than $2R$.

\paragraph{Keeping outside paths short.}
Within each class color the blocks so that supports
of one color are at distance greater than $\ell$ in
the full graph. Bounded degree and bounded support size
give boundedly many colors. Indeed, each bounded-radius
neighborhood contains boundedly many edges, and no two supports
share an edge. Process the classes in order,
and within each class take one color at a time.

Fix any order within each color. At a block's turn consider
the edges of the other blocks.
An earlier block contributes its contacts and internal
joins, a later one its cuts. This outside graph has degree
at most two, since each slot is used by at most one
block and at most once in either state of that block.

The distance rule for joins excludes only short cycles. A join
could still close a long cycle of pieces. We bound the lengths of
the outside paths that could complete such a cycle as follows.

Discard blocks in two stages. First discard each independently
with probability $\delta$. A discarded block contributes no edges
at any time. Next discard every remaining block from whose support
a path of length $\ell$ starts in its outside graph after the first
stage. Other supports of the same color are out of range, so
their order is immaterial.

Before either stage, each of at most $2R$ starting vertices
admits at most two such simple paths, by the degree bound. Each
path uses at least $\lceil\ell/R\rceil$ blocks, since each block
contributes at most $R$ edges. Its probability of surviving the
first stage is therefore at most $(1-\delta)^{\lceil\ell/R\rceil}$.
By a union bound and summation over cuts, the expected number
of cuts discarded over both stages is at most
\[
  \bigl(\delta+4R(1-\delta)^{\lceil\ell/R\rceil}\bigr)n .
\]
By the choice of $\delta$ and $\ell$, this is at most $n/b$.
Fix an outcome attaining that bound. Discarding additional
blocks in the second stage only removes edges.

\paragraph{Why the concatenation works.}
Start with the intervals split at the cuts of all discarded
blocks. Inductively suppose the specified edges form paths.
Just before a surviving block runs, the current pieces are
exactly the components of its outside graph together with
its own cuts, including isolated items. The outside graph
is therefore a union of paths. No piece meets two supports
of the current color. Otherwise a segment from the last
point on one support to the first point on the other would
be an outside path of length greater than $\ell$, contrary
to the second discard rule.

Consider two distinct positions on the block's support joined
by an outside path, allowing a path of length zero at a repeated
vertex. Its length is less than $\ell$. Together with the
intervening segment of the support it forms a closed trail of
length less than $\ell+2R$, since the two edge sets are disjoint.
Every edge of this trail lies on a short cycle. The choice of
$g$ therefore excludes a join anywhere on the trail.

It follows that the two positions belong to the same constituent
row $W_i$, since moving between rows along the support crosses a
join. Thus even after adding the block's own cuts to the outside
graph, no piece connects different rows. Moreover, every outside
path contributing a projected link uses only cuts and contacts.
These edges are present in the original plan at the same point
in the class, with discarded rows also executed at their allotted
times. Rows of that class use disjoint pieces in the original
plan. Hence each $W_i$ can only have lost projected links and
still works by \cref{rem:mono}.

Concatenate the witnessing lists of pieces in row order and
put unused pieces last. When $W_i$ starts, the material from
earlier rows forms a prefix. It contains no cut of the combined
row still to be visited, so it moves as a unit. Erasing
this material after each flip gives exactly the execution of $W_i$
on its own. Later lists remain untouched. For $i>1$ the first
flip joins the last output of
$W_{i-1}$, then at the top, to the first input of $W_i$.
This realizes every internal join. A successful execution
leaves paths, completing the induction. Each color within
a class now gives one class of combined rows for \cref{prop:count}.

\begin{proof}[Conclusion of the proof of \cref{lem:two}]
  On each side we start with at most $\lambda+n/b$ pieces.
  Preparing any signed order costs at most three flips per
  piece. The number of new classes is bounded in terms of
  $b,B,D_0$ alone, and each combined row has at most $R=bB$
  cuts. Apply \cref{prop:count} with error $1/b$ on each side.
  For all sufficiently large $n$ the two plans together cost at most
  \[
    (n-|F|)+(n-|E|)+O(\lambda+n/b) .
  \]
  A discarded block of $k$ cuts loses just $k-1$ prescribed
  edges, counting both contacts and joins. Thus even if the
  two sides discard different blocks, at most $2n/b$ edges
  are lost this way. We also lose $O(\lambda+n/b)$ joins at
  block boundaries. The two final orders therefore have in common
  at least
  \[
    |F|+|E|+|T|-O(\lambda+n/b)=n-O(\lambda+n/b)
  \]
  specified adjacencies, with compatible signs. Reordering
  the resulting $O(\lambda+n/b)$ pieces and undoing the
  second plan suffices. All constants multiplying $\lambda+n/b$
  are absolute. Since $2n-|F|-|E|=n+h$, choosing $b$ large
  enough in terms of $\eps$ and then $n$ large enough in terms
  of $b,B,D_0$ gives the stated uniform bound.
\end{proof}

\section{Batching a single row type}\label{sec:count}

We prove \cref{prop:count}. Within each class sort the
rows by \emph{type}. This records the bands in one working
order and orientation, naming cuts by visit number and
ignoring the rest of each piece. There are boundedly
many types since each has at most $R$ cuts. Let $L=L(M,R)$
bound the number of class and type pairs. We want to execute
$a$ copies of one type with a preparation cost independent of $a$.

Mark just the pieces of the chosen copies. Flips respecting
pieces project to flips on the marked list. To rearrange
$c$ consecutive segments of this list we can therefore use
at most $3c$ preparatory flips. End each prefix just before
the next marked piece, or at the bottom.

\subsection{One execution gives a batch}\label{sec:tokens}

Fix a working order of $r$ bands $\beta_1,\ldots,\beta_r$ for
a single row. A column is the set of pieces corresponding to
one band in $a$ copies of the row. We first describe the action
of a single copy.

Insert gaps before, between and after the bands of one copy,
giving
\[
  G_0 \beta_1 G_1 \cdots \beta_r G_r .
\]
The visits never split a gap. After deleting the active
bands they induce a signed permutation $\pi$ of the gaps,
independent of what we put in them. For example, visiting
two separate cuts in the word \word{ab} acts on the three
gaps by
\[
  G_0\,\word{a}\,G_1\,\word{b}\,G_2
  \ \longmapsto\ \overline{G_0}\,G_1\,\word{b}\,G_2
  \ \longmapsto\ \overline{G_1}\,G_0\,G_2 .
\]

Give each gap a positive integer width, measured in tiles.
Let $N$ be the total number of tiles. Each tile has two ends,
which are exchanged when the tile turns over. Number the $2N$
end positions in order, ignoring bands. Let $\sigma$ take each
end to its position after $\pi$. The two
positions at boundary $i$ are the last end of $G_{i-1}$
and the first of $G_i$.

\begin{lemma}[Choosing tile ends]\label[lemma]{lem:tiles}
  For every signed permutation $\pi$ of $r+1$ gaps, one can
  choose positive widths with $N\le (r+1)3^{2r}$ tiles in total
  and select one end position at each of the $r$ boundaries
  so that the selected positions lie in distinct orbits of
  $\sigma$.
\end{lemma}
\begin{proof}
  Start with one tile per gap. Make a multigraph on the
  orbits meeting boundaries, with an edge between the orbits
  at each boundary. In a forest, root each tree and select
  the position in the child orbit. Otherwise direct a simple
  cycle, possibly a loop or two parallel edges. In each orbit
  on the cycle let $\alpha$ be the position from the incoming
  edge and $\omega$ the one from the outgoing edge. They are
  distinct even for a loop. Mark the
  positions on the $\sigma$-orbit from $\alpha$ up to but excluding
  $\omega$. At each marked end insert a tile next to that end
  in its own gap, outside the old tile.

  The old positions survive as a union of orbits. To see this,
  consider the spaces between old tiles and at the two extremes.
  Each space is incident with one or two old ends. If $\chi(x)$
  indicates a mark, the number of inserted tiles in a space
  is the sum of $\chi(x)$ over its incident ends. After the
  permutation it is the sum of $\chi(\sigma^{-1}x)$ there,
  since every insertion travels with its old end.
  The difference in the summands is $+1$ at each $\alpha$ and
  $-1$ at each $\omega$, and zero elsewhere. At each cycle edge
  the two changes occur in the same space and cancel.
  Consequently the old tile ends occupy the same set of
  positions before and after, with the old permutation on
  that set.

  Every old boundary orbit still occurs, since each cycle
  orbit kept its unmarked $\omega$. At the opposite side of this
  boundary there is now an inserted end in a new orbit.
  Thus the number of represented orbits increases. It cannot
  exceed $2r$, and each step at most triples $N$. Starting
  with $r+1$ tiles, we therefore reach a forest within $2r$
  steps and obtain the stated bound.
\end{proof}

\begin{lemma}[Executing a batch]\label[lemma]{lem:batch}
  For each $a\ge1$ there is a prescribed order of the $a$ copies
  in each column with the following property. Suppose the columns
  are consecutive segments of the marked list, with uniform
  orientation within each column. Read each column in its
  reference orientation, turning it over if necessary. If the
  resulting orders are the prescribed ones, we can execute the
  $a$ copies in sequence with at most $6(r+1)3^{2r}$ preparatory
  flips and no extra flips during the visits.
\end{lemma}
\begin{proof}
  Use the widths and positions from \cref{lem:tiles}. Let each
  tile hold two lists of pieces, one read inwards from each end.
  In each round take band $\beta_i$ from the tile end currently
  at the selected position $e_i$ of boundary $i$. The remaining
  tiles, including empty ones, form the gaps of this copy.
  Its visits permute the gaps by $\pi$. Regroup the tiles at
  the original widths for the next round.

  This regrouping is on the projected list. Unmarked pieces
  and fragments of previously visited bands lie in the gaps
  before, between or after the current active bands. No visit
  splits any such gap, and $\pi$ is independent of its contents.
  We may therefore ignore these pieces and fragments in tracking
  the tiles, even when they separate two entries of one list.

  Thus the ends move by $\sigma$ each time. Round $\nu$, starting
  at zero, uses original end $\sigma^{-\nu}(e_i)$ for band
  $\beta_i$. This determines how to fill the lists in advance.
  By the orbit condition each original end supplies at most one
  kind of band. It always supplies it in the same
  orientation, since it must face the same boundary from
  the same side. Put its copies in chronological order from
  that end, turning them over in advance if that end will be
  reversed when used. Empty lists cause no problem.

  In column $i$ prescribe the concatenation of all its lists,
  each read in reference orientation. Rearranging and turning
  over at most $2N$ lists puts them in their initial tile
  positions at a cost of at most $6N$ preparations.
\end{proof}

\subsection{Finding the prescribed orders}\label{sec:box}

A state consists of the set of rows already executed and
a signed order of the resulting $j$ pieces. The set determines
the pieces by disjointness within a class. Write
$\ord_j=2^j j!$. We will keep at least $e^{-Dn}\ord_j$
states, for bounded $D$, throughout the execution.

\begin{lemma}[Finding batches]\label[lemma]{lem:boxes}
  Fix $\eta>0$ and positive integers $a,r$. There is a constant
  $c=c(\eta,a,r)$ such that for every $D\ge0$ and all sufficiently
  large $n$ the following holds. Consider a family of at least
  $e^{-Dn}\ord_j$ states with $j$ pieces, each with at least
  $\eta n$ remaining rows of the current type with $r$ bands.
  At least half the states admit at least $e^{-c(D+1)}n^a$
  ordered batches of $a$ such rows satisfying the column
  conditions of \cref{lem:batch}.
\end{lemma}
\begin{proof}
  Divide ranks $1,\ldots,n$ into $\kappa=\lceil e^{c_0(D+1)}\rceil$
  successive bins of size at most $\lceil n/\kappa\rceil$, leaving
  ranks above $j$ unused. For each remaining row of this type
  record its $r$ bin numbers and orientations. At least $\eta n/2$ rows
  have heavy records, those occurring at least
  $\tau=\eta n/(2(2\kappa)^r)$ times.

  For one orientation vector consider the heavy records as a
  subset of $[\kappa]^r$. A full box of $ar$ values per coordinate
  suffices. Thin to $a$ values per coordinate with disjoint
  ranges. Take the coordinate with smallest $a$th value, keep
  its first $a$ values and discard values up to this threshold
  in all other coordinates. This removes at most $a$ values
  from each, so we can repeat until all ranges are chosen.
  Assign the $a$ copies to the chosen bins in each coordinate
  in the prescribed order, accounting for orientation. Choosing
  a row for each resulting record gives at least $\tau^a$ batches.

  A full box is a complete $r$-partite $r$-uniform hypergraph,
  with one part for each coordinate. For $r\ge2$, Erd\H{o}s's
  bound for such hypergraphs gives a stronger estimate on the
  size of a set with no full box~\cite[Corollary to Theorem~1]{Erdos1964}.
  The following averaging argument gives the estimate we need.
  For a set of density $\xi$, sampling $ar$ independent
  uniform values per coordinate with replacement gives a
  grid contained in the set with probability at least $\xi^{(ar)^r}$. Start
  with one point and duplicate one coordinate at a time.
  Conditional on the other coordinates the success probability
  is raised to the power $ar$, so Jensen's inequality gives
  the bound. The probability of a repeat within any coordinate is
  $O_{a,r}(1/\kappa)$. In the absence of a full box, a contained
  grid must have such a repeat.
  Thus failure implies that, over all orientations, the heavy
  records use just $O(\kappa^{r-\rho})$ bin tuples, for
  $\rho=(ar)^{-r}$.

  Fix such a set of tuples and the processed rows. In a uniform
  order expose the ranks of $\lfloor\eta n/4\rfloor$ specified
  remaining rows of this type. At least $r\eta n/2$ ranks
  remain available throughout because the remaining rows use
  disjoint pieces. Each bin contains at most $2n/\kappa$ ranks for
  $n\ge \kappa$. Thus any tuple has conditional probability
  $O_{\eta,r}(\kappa^{-r})$, and the probability of hitting the set
  is at most $C_1 \kappa^{-\rho}$ per row for a constant $C_1$.
  There are at most $2^{2n}$ choices of processed and specified rows and
  $2^{\kappa^r}$ choices of the set. Since a failing state has at
  least $\eta n/2$ heavy rows, the number of failing states
  divided by $\ord_j$ is at most
  \[
    2^{2n+\kappa^r}(C_1\kappa^{-\rho})^{\lfloor\eta n/4\rfloor}.
  \]
  Taking $c_0$ sufficiently large in terms of $\eta,a,r$ makes
  the exponential rate in $n$ less than $-D-1$. For fixed $D$
  the factor $2^{\kappa^r}$ is constant, so the bound is less than
  $\tfrac12 e^{-Dn}$ for large $n$. By definition of $\tau$,
  we have $\tau^a\ge e^{-c(D+1)}n^a$ for some $c=c(\eta,a,r)$.
\end{proof}

\subsection{Keeping enough orders}

\begin{proof}[Proof of \cref{prop:count}]
  Let $H=6(R+1)3^{2R}$ bound the cost of preparing a batch,
  including a single row. Choose an integer $a$ and then
  $\eta>0$ so that $H/a\le\eps/2$ and $HL\eta\le\eps/2$.
  Start with all signed orders, so $D=0$. For each type use
  batches of $a$ while at least $\eta n$ copies remain. For
  each choice in \cref{lem:boxes} use one execution from
  \cref{lem:batch}. We claim that each new state has bounded
  multiplicity.

  Indeed, the exposed end at the top belongs to a unique
  original cut, identifying the last visit. Flip just before
  its other end to undo the visit. Continue through the batch. This recovers
  the selected rows, the previous pieces and which ones were
  marked. To undo each preparation we need only the number
  of marked pieces in its prefix, since the next marked piece
  is unchanged or the prefix was the whole stack. For at most
  $H$ preparations the multiplicity is at most
  $A_a=(H+1)(aR+1)^H$. For a single row the bound is $A_1$.

  Each row adds one piece, so $\ord_{j+a}/\ord_j\le(2n)^a$.
  Dividing the number of executions by the multiplicity bound
  gives at least
  \[
    \frac{e^{-Dn}\ord_j\,e^{-c(D+1)}n^a}{2A_a}
    \ \ge\ e^{-Dn-C(D+1)}\ord_{j+a}
  \]
  distinct new states for a constant $C$ uniform over the types.
  Thus a full batch replaces $D$ by at most $D+C(D+1)/n$.

  Execute the last $d<\eta n$ rows of each type singly, using
  all $d!$ orders. With multiplicity at most $A_1$ per row,
  this increases $D$ by at most
  \[
    n^{-1}\log\bigl((2A_1 n)^d/d!\bigr)=O(1),
  \]
  since $d!\ge(d/e)^d$ for $d>0$. There are at most $L$
  tails and $n$ full batches. Thus $D$ stays bounded, since
  $(1+C/n)^n\le e^C$. The estimates in \cref{lem:boxes} are
  uniform over this bounded range of $D$ because $\kappa$ is bounded.

  In particular the final family is nonempty, so some initial
  signed order admits the whole execution. The number of extra
  flips is at most $H(n/a+L\eta n)\le\eps n$. Each preparatory
  flip ends at a piece boundary by construction.
  This proves the proposition and completes the proof of
  \cref{thm:main}.
\end{proof}

\section*{AI disclosure}

We interacted with generative AI tools including OpenAI's ChatGPT and Codex,
and Anthropic's Claude, over a few months, to explore proof strategies,
develop and simplify arguments, and carry out supplementary computational checks.
These tools also supported literature review,
as well as the drafting and editing of the manuscript.
The authors have carefully examined all AI-assisted material and
take full responsibility for the contents of the paper.

\bibliographystyle{alphaurl}
\bibliography{references}
\end{document}